\documentclass[onecolumn,prb]{revtex4-2}
\usepackage{graphicx,psfrag,color}
\usepackage{slashed,amssymb}
\def\no{\noindent}
\def\bc{\begin{center}}
\def\ec{\end{center}}

\def\beq{\begin{equation}}
\def\eeq{\end{equation}}

\def\br{{\bf r}}

\def\bR{{\bf R}}
\def\bc{{\bf c}}

\def\be{{\bf e}}

\begin{document}

\title{Boundary-induced orbital magnetism in a massive Dirac disk}

\author{Klaus Ziegler$^{1,2}$, Roman Ya. Kezerashvili$^1$, Andrii Iurov$^3$, and Ara Sedrakyan$^4$\\
$^1$Physics Department, New York City College of Technology,\\
The City University of New York, Brooklyn, NY 11201, USA\\
$^2$Institut f\"ur Physik, Universit\"at Augsburg, D-86135 Augsburg, Germany
$^3$Alikhanyan National Science Laboratory, Br. Alikhanian 2,
Yerevan 0036, Armenia\\
$^4$Department of Physics and Computer Science, Medgar Evers College, \\
The City University of New York, Brooklyn, NY 11225, USA\\
}
\date{\today}

\maketitle

\no
Abstract:

We investigate the interplay between sample geometry, boundary conditions, and electronic currents in a two-dimensional 
massive Dirac system confined to a circular disk. The MIT bag boundary condition lifts the angular-momentum degeneracy 
and supports a finite set of exponentially localized in-gap edge modes exclusively for positive Dirac mass. In contrast, bulk 
modes exist for either sign of the mass and exhibit oscillatory radial profiles. The boundary condition imposes a 
tangential spinor polarization, enabling individual eigenstates to carry azimuthal currents even in the absence of external electromagnetic fields. We examine the relation between spectral symmetry, edge-mode occupation, and equilibrium 
circulating currents, as well as the current response to a perpendicular magnetic field. The finite number 
of in-gap modes allows their contribution to the current to be evaluated without ultraviolet regularization. Our results reveal 
a geometry-dependent mechanism for controlling localized orbital currents through the sign and magnitude of the Dirac 
mass.

\begin{figure}[t]
\begin{center}
a)
\includegraphics[width=0.15\linewidth]{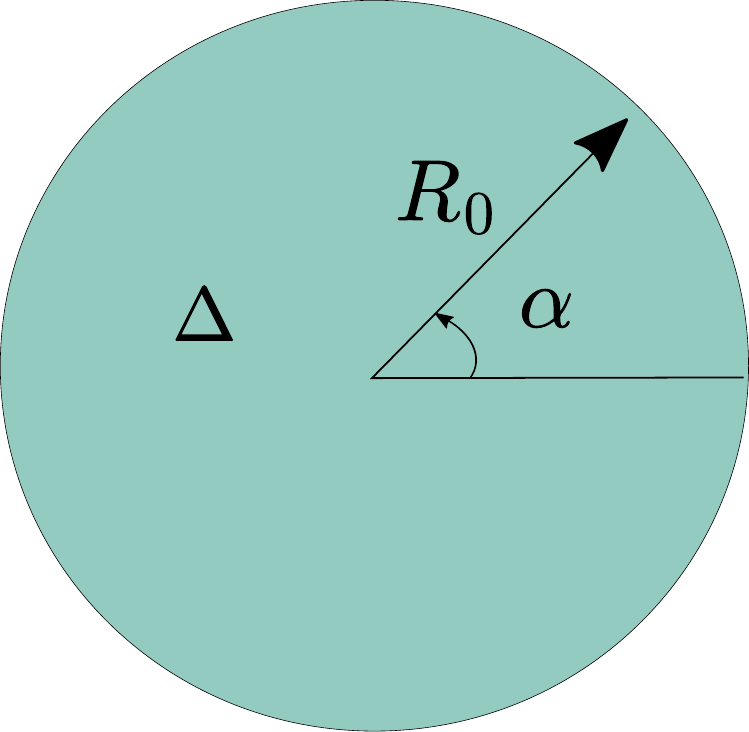}
\hskip1cm
b)
\includegraphics[width=0.25\linewidth]{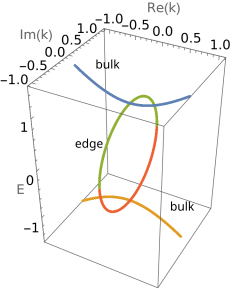}
\caption{a) 2D Dirac disk and b) its dispersive spectrum with the complex spectral parameter $k$. 
Boundary conditions are ignored here.
}
\label{fig:1}
\end{center}
\end{figure}


\section{Introduction}

The interplay between electronic band structure and sample geometry gives rise to a variety of phenomena in confined quantum systems. A particularly intriguing example is the emergence of equilibrium circulating currents, which have been extensively studied in mesoscopic rings and quantum dots~\cite{buttiker83,avishai93}. In two-dimensional (2D) chiral materials, the internal spinor structure of the electronic states provides an additional mechanism for the formation of such currents. Unlike conventional Schrödinger particles, whose current operator explicitly depends on momentum, Dirac fermions carry currents determined by their local spinor polarization. Consequently, stationary electronic states can support circulating currents even in the absence of external electromagnetic fields.

Massive 2D Dirac fermions provide a fundamental model for the electronic properties of gapped chiral materials, including magnetic topological insulators and quantum anomalous Hall systems. While the electronic spectrum and electromagnetic response of translationally invariant Dirac systems have been studied extensively, spatial confinement introduces additional spectral and transport properties that depend sensitively on the boundary conditions. In particular, the interplay between the Dirac mass and the boundary-induced spinor polarization can support localized edge states whose properties differ qualitatively from those of the extended bulk states.

The spectral properties of confined Dirac operators have attracted considerable attention in mathematical physics and quantum field theory. Spectral asymmetry~\cite{niemi83,berry87}
associated with MIT bag boundary conditions was investigated for massless Dirac operators on a 
disk~\cite{beneventano02,kirchberg06,mello10}. The effect of spectral asymmetry in the presence of a magnetic field was
discussed theoretically~\cite{boettcher20} and also observed experimentally~\cite{wang24}.
Boundary-induced fermionic charge and azimuthal currents were subsequently studied for massive Dirac fermions confined to a circular ring in the presence of magnetic flux~\cite{mello10,bellucci16}. The latter geometry, however, differs fundamentally from a simply connected disk penetrated by a homogeneous magnetic field. Whereas the magnetic flux through a ring can affect the electronic states through the Aharonov–Bohm effect without a local magnetic field, a homogeneous field penetrating a disk couples directly to the electronic states throughout the sample. 

In this work, we investigate the spectral properties and spatial current distributions of massive Dirac fermions confined to a circular disk by the MIT bag boundary condition~\cite{chodos74}. 
This boundary condition prevents radial current flow while imposing a tangential spinor polarization at the sample boundary. A remarkable consequence is the selective formation of in-gap edge states for one sign of the Dirac mass. The finite disk 
geometry restricts the number of admissible angular momenta, yielding a finite set of exponentially localized edge states 
whose contribution to the electronic current can be evaluated without ultraviolet regularization.
We investigate the current response to a weak perpendicular magnetic field by treating the associated vector potential as a perturbation. In the absence of translational invariance, the electromagnetic response is governed by a spatially nonlocal 
current-current correlation function. This formulation allows us to examine the contributions of the confined electronic modes 
to the magnetic response and to distinguish field-induced currents from equilibrium circulating currents.

Our analysis demonstrates that the combination of a massive Dirac Hamiltonian, a finite circular sample geometry and
MIT bag boundary conditions creates a finite number of current-carrying edge modes for a positive
Dirac mass, where the boundary condition causes a lifting of the angular momentum degeneracy. 
This may provide a theoretical basis for controlling orbital currents in confined chiral materials with implications for 
the design of nanoscale magnetic and electromagnetic devices.

\section{Model}

Our chiral electronic system is defined by the $SU(2)$ Dirac Hamiltonian
\beq
\label{Hamiltonian00}
H_D=h_1\sigma_1+h_2\sigma_2 + M\sigma_3
\eeq
with $h_1=iv\partial_x$, $h_2=iv\partial_y$, the Fermi velocity $v$, and Pauli matrices $\{\sigma_j\}$.
The symmetry $\sigma_1 H_D^*\sigma_1=-H_D$ implies a symmetric spectrum, in which the eigenmodes
are related by $\Psi_{-E}=\sigma_1\Psi^*_E$. It is known that the spectral symmetry can be broken 
by boundary conditions~\cite{kirchberg06,bellucci16}. This happens if $\Psi_{E}$ and $\Psi_{-E}$ do not
obey the same boundary conditions. However, in the following we will choose boundary conditions which
obey the symmetry of the Hamiltonian.
In the following we consider a finite disk with radius $R_0$ to study the edge modes of the 2D Dirac operator
and the currents generated by a homogeneous magnetic field. 

Using a polar-coordinate representation, the 2D Dirac operator $H_D$ reads
\beq
\label{dirac2}
H_D
=\pmatrix{
M &  ie^{-i\alpha}(\partial_r-\frac{i}{r}\partial_\alpha) \cr
ie^{i\alpha}(\partial_r+\frac{i}{r}\partial_\alpha) & -M \cr
}
,
\eeq
where we have absorbed $\hbar v$ into $1/r$ and $M$.
The factorized ansatz 
\beq
\label{Phi_E0a}
\Psi_{s,k,n}(\alpha,r)
=\frac{1}{{\cal N}_{s,k,n}}\pmatrix{
\phi_{n}(kr) \cr
i\rho_{s,k} \phi_{n+1}(kr) e^{i\alpha}\cr
}
e^{in\alpha}
\ \ (n=0,\pm 1,\ldots, )
\eeq
with
$\rho_{s,k}=(M-s\sqrt{M^2+k^2})/k$, the band index $s=\pm 1$ and the eigenvalues $E=s\sqrt{M^2+k^2}$. 
Subsequently we will use the dimensionless parameters
$\mu =MR_0/\hbar v$, $\epsilon=ER_0/\hbar v$, and $q=kR_0/\hbar v$, which yields
$\rho_{s,q}=(\mu-s\sqrt{\mu^2+q^2})/q$. The normalization reads 
\beq
\label{norm00}
{\cal N}_{s,k,n}^2=
2\pi\int_0^{R_0}(|\phi_{n}(kr)|^2+|\rho_k \phi_{n+1}(kr)|^2) rdr
.
\eeq
In the eigenvalue equation the spinor components $\phi_n$ satisfy 
the Bessel equation if $n$ is an integer or a half-integer~\cite{abramowitz+stegun}.
Real values of $k$ are associated with bulk modes,
while edge modes are created by an analytic continuation $k\to ik$ with eigenvalues 
$s\sqrt{\mu^2-q^2}$~\cite{ziegler25b}.
In Eq. (\ref{Phi_E0a})
$\phi_n(kr)$ are Bessel functions $J_n(kr)$, $Y_n(kr)$ for the bulk and modified Bessel functions 
$I_n(kr)$, $K_n(kr)$ for the edge, respectively. $K_n(kr)$ is ruled out for the full disk due to its divergence at $r=0$.
The eigenvalues represent a dispersive spectrum with a complex spectral parameter $k$ (cf. Fig. \ref{fig:1}b)
that are degenerate with respect to the angular quantum number
$n=0,\pm 1,\ldots$, since $H_D$ is rotational invariant and the angular momentum operator 
commutes with $H_D$.

Spectral properties are characterized by the spectral asymmetry matrix
\beq
\label{asymm_matrix}
\mathcal{S}_H(\mathbf r)
=\sum_{s,k, n}{\rm sgn}(E_{s,k})\Psi_{s,k,n}(\mathbf r)\Psi_{s,k,n}^\dagger(\mathbf r)
\eeq
with the outer product of the spinor edge eigenfunctions. In general, this expression must be regularized
due to the divergent sum. However, if we restrict the sum to edge modes there is only a finite
number of eigenfunctions with well-behaved modes. In this case no regularization is required.
The current operator of the Dirac Hamiltonian is proportional to the Pauli matrix vector 
$\vec{\sigma}=(\sigma_x,\sigma_y)$ and reads with the electron charge $e$
\beq
\label{current_op1}
\vec{j}_D=-\frac{ie}{\hbar}[H_D,\vec{r}]=ev\vec{\sigma}
.
\eeq
Unlike the current operator of a Schrödinger particle, the Dirac current operator $\vec{j}_D$ is 
independent of the momentum and the vector potential. Its expectation value is 
determined by the local spinor polarization, such that the current density becomes
\beq
\label{current000}
\frac{ev}{2}{\rm Tr}_2
\left[
\bf{\sigma}\mathcal{S}_H(\mathbf r)
\right]
,
\eeq
where the trace acts on the two-dimensional space spanned by the Pauli matrices. 
Thus,  a current can exist on a massive Dirac disk
because the Dirac mass breaks time-reversal symmetry. The resulting 
current is an equilibrium circulating current rather than a transport current driven by an external field.
This phenomenon is closely related to spontaneous orbital magnetization and the quantum anomalous 
Hall effect~\cite{koshino10,ominato12} and reflects the fact that the current 
operator is invariant under the symmetry transformation 
\[
ev\sigma_1\vec{\sigma}^*\sigma_1=ev\vec{\sigma}
\]
that reverses the sign of  the Hamiltonian.
Consequently, the velocity, and therefore the current, do not change under $E\to -E$ for
individual states. Thus, if the particle-hole symmetry holds, the contributions of the 
$\pm E$ paired states cancel in the sum of Eq. (\ref{current000}) without an external field.

\section{Boundary conditions}

\begin{figure}[t]
\begin{center}
a)
\includegraphics[width=0.55\linewidth]{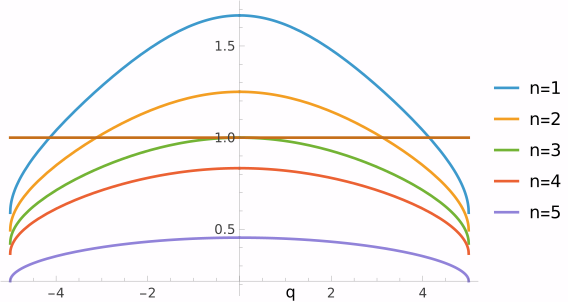}\\
b)
\includegraphics[width=0.55\linewidth]{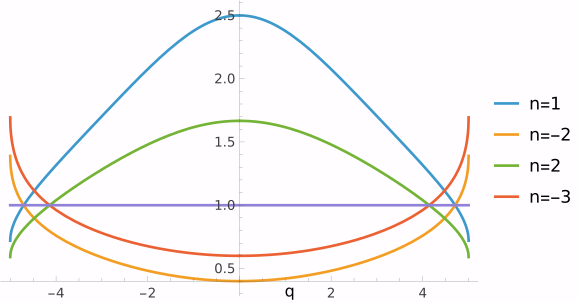}
\caption{Graph of the function $\rho_q I_{n+1}(q)/I_n(q)$ with $\mu=5$.
The value 1 of this function satisfies the boundary condition with the solution for $\pm q_n$. a) There exists no solution
for the angular momentum parameter $n>4$. b) Solutions for negative eigenvalues with $n>0$ 
are paired with solutions for positive eigenvalues with $-n-1$.
}
\label{fig:2}
\end{center}
\end{figure}

We consider now a circular disk of a chiral material that is embedded into another two-dimensional 
material.
A standard physical boundary condition is that there is no current flowing through the boundary
at $R=R_0$ (MIT bag), which is the condition $\sigma_t\Psi=\Psi$ of the tangential current $\sigma_t$
and reads
\beq
\label{bc0}
\pmatrix{
1 & ie^{-i\alpha} \cr
-ie^{i\alpha} & 1 \cr
}\pmatrix{
\phi_n(q)e^{in\alpha} \cr
i\rho_{s,q}\phi_{n+1}(q)e^{i(n+1)\alpha} \cr
}=\pmatrix{
0\cr
0\cr
}
,
\eeq
which implies
\beq
\label{bag_bc}
\phi_{n}(q) =\frac{\mu-\epsilon_{s,q}}{q} \phi_{n+1}(q)
.
\eeq
We note that this boundary condition lifts the degeneracy with respect to the angular momentum $n$,
since the solution $q_n$ depends on the index of the Bessel functions.
It is a condition for bulk modes with $\phi_n=J_n$ or $\phi_n=Y_n$  as well as for the edge modes
with $\phi_n=I_n$.
For the bulk modes this gives a discrete set $q_{n,j}$ ($j=0,1,\ldots$), where the corresponding modes are 
orthogonal for different $q_{n,j}$ to guarantee self-adjointness~\cite{bellucci16}. 
For the edge modes, on the other hand, this condition has only solutions for $I_n$ with $\mu>0$:
two with $\pm q_{n}$ if $\epsilon<0$ and $n>0$ and two $\pm q_{n}$ if $\epsilon>0$ and $n<0$.
For the negative-energy branch with $ n \geq 0 $, the in-gap quantization condition gives, 
as the level approaches the lower gap edge $\epsilon=-\mu$,
\beq
\lim_{q\to 0}
\frac{\mu-\epsilon}{q}\frac{I_{n+1}(q)}{I_n(q)}
=\frac{\mu}{n+1}
.
\eeq
The threshold for a strictly in-gap level is therefore
$\mu=n+1$, with the level entering the gap for $n+1<\mu$.
For $\mu=5$, the $n=4$ level lies at the gap edge, while
$n=0,1,2,3 $ give strictly in-gap levels on the negative-energy
branch in Fig. \ref{fig:2}a.
The boundary condition obeys the particle-hole symmetry of the Hamiltonian due to 
$\sigma_1\sigma_t^*\sigma_1=\sigma_t$.  Since the eigenspinor transforms as
$\Psi_{-1,k,n}=\sigma_1\Psi_{1,k,n}^*=i\rho_{-1,k}\Psi_{1,k,-n-1}$, we obtain the relation 
$\epsilon_{q_n}=-\epsilon_{q_{-n-1}}$ for the eigenvalues with different angular momentum (cf. Fig. \ref{fig:2}b).
Some results for specific values of $q_n$ and $M$ are listed in Tables I and II. 

\begin{table}[h!]
    \centering
    \label{tab:1}
    \begin{tabular}{|c|c|c|c|c|}
        \hline
        $\mu$  & $q_1$ & $\epsilon_{q_1}$  & $\rho_{-1,q_1}^2$\\
        \hline
       10 &  $ \pm 9.98 $   & $-1.58 $ & $1.38 $ \\ 
        5 &  $ \pm 4.71$  & $-1.69 $  & $2.02 $  \\ 
        5/2 &  $ \pm 1.61$   & $-1.91$ & $7.51 $  \\ 
        20/9 &  $\pm 1.05$ & $-1.96 $ & $15.85 $  \\ 
                \hline
    \end{tabular}
     \caption{Dimensionless edge mode parameters for $n=1$.}
  \end{table}
  
  \begin{table}[h!]
    \centering
    \label{tab:2}
    \begin{tabular}{|c|c|c|c|c|c|}
        \hline
        $n$ &  $\mu$  & $q_n$  & $\epsilon_{q_n}$  &  $\rho_{-1,q_n}^2$ \\
        \hline
        2 & 5 &  $ \pm 4.14$  & $-2.80$  & $3.52$  \\
        3 & 5 &  $\pm 3.25$ & $-3.90 $  & $8.29 $  \\
                \hline
    \end{tabular}
     \caption{Dimensionless edge mode parameters for $n=2,3$.}
  \end{table}

\begin{figure}[t]
\begin{center}
\includegraphics[width=0.9\linewidth]{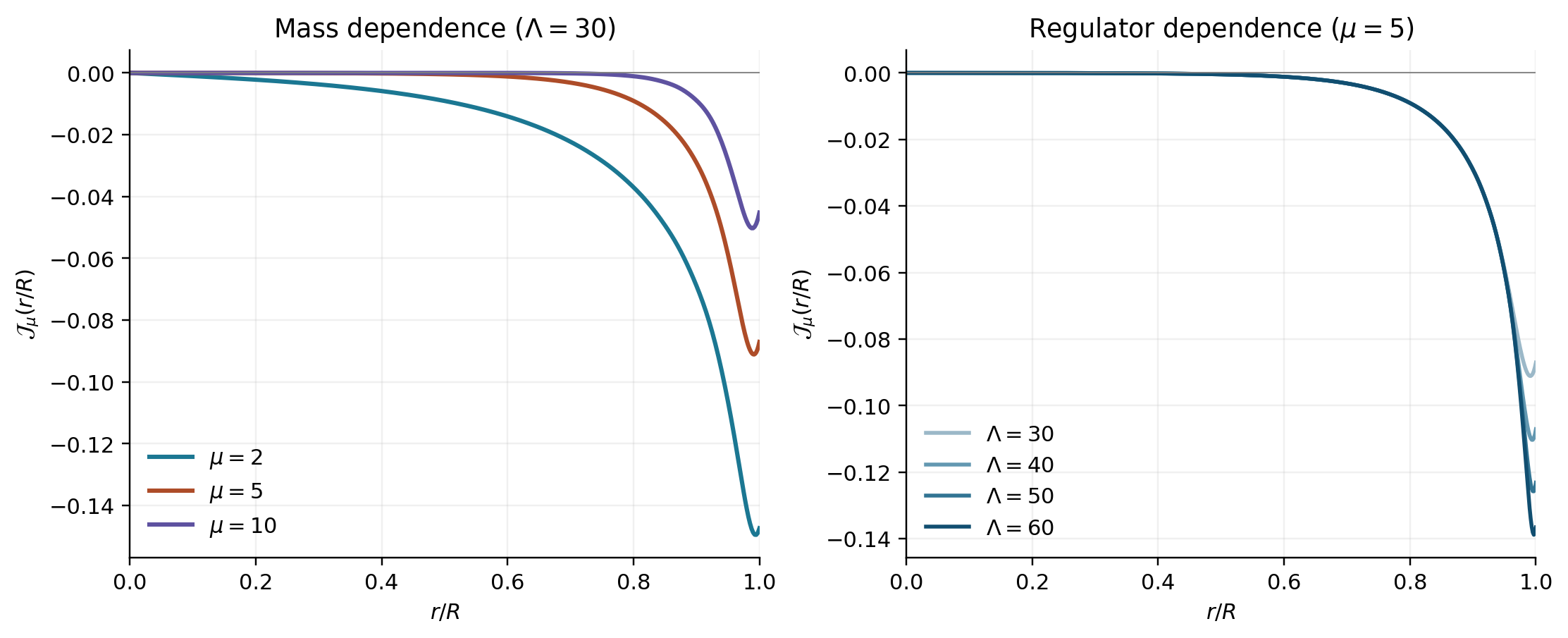}
\caption{Azimuthal bulk current profile ${\cal J}$ in radial direction for different dimensionless mass 
parameters $\mu=MR_0/\hbar v$ (left panel) and different ultraviolet cut-off parameters $\Lambda$ (right panel).
The non-monotonic behavior near $r/R_0=1$ is caused by the cut-off effect.
}
\label{fig:3}
\end{center}
\end{figure}

\begin{figure}[t]
\begin{center}
\includegraphics[width=0.55\linewidth]{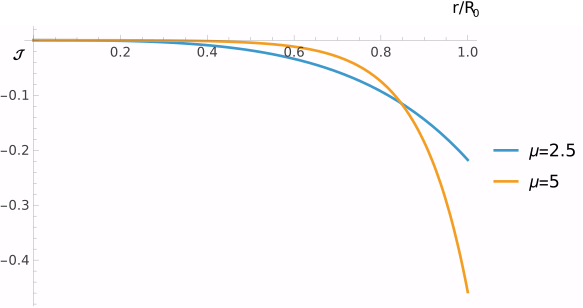}
\caption{Azimuthal edge current profile ${\cal J}$ in radial direction as a function of $r/R_0$ 
with $n=1$ and $\mu=2.5$, $\mu=5$.
}
\label{fig:4}
\end{center}
\end{figure}

\section{Linear response}

Next we couple a gauge field $\vec{A}$ to the Dirac fermions.
In condensed matter physics we can ignore the gauge 
field fluctuation while retaining its minimal coupling to Dirac fermions $e\vec{A}\cdot\vec{\sigma}$, since
the gauge field is treated as a non-dynamical background field rather than a quantized, 
fluctuating field with the kinetic term $F_{\mu\nu}F^{\mu\nu}/4$. 
This approximation is justified because the external electromagnetic field is typically controlled by 
a classical macroscopic laboratory apparatus~\cite{fradkin}.
Under this assumption, we study the scattering of the electronic eigenmodes at a vector 
potential $\vec{A}$ and evaluate the resulting current density for a weak perturbation with
$A_\mu\ll q/R_0v e$. To this end,
we expand the logarithm of the Dirac fermion determinant up to second order in the
vector potential. We note that there is a linear term in $A_\mu$, but since we are interested in 
constant-time currents, this term does not contribute because it oscillates with the 
eigenenergies. Usually performed in momentum space~\cite{fradkin},
in the absence of translation invariance the second-order term can be written in real-space
representation as a quadratic form of the vector potential in time representation as
\beq
\Gamma^{(2)} = -\frac{1}{2}\sum_{\mu,\nu}\sum_{\br,\br'}\int_{-\infty}^\infty K_{\mu\nu,\br\br'}(\tau)
\int_{-\infty}^\infty A_{\mu,\br}(t) A_{\nu,\br'}(t-\tau) dt d\tau
,
\eeq
where the time-dependent kernel 
\[
K_{\mu\nu,\br\br'}(\tau)={\rm Tr}_2[G^{>}_{\br,\br'}(\tau)\sigma_\mu G^{<}_{\br',\br}(-\tau)\sigma_\nu
+G^{<}_{\br,\br'}(\tau)\sigma_\mu G^{>}_{\br',\br}(-\tau)\sigma_\nu]
\]
represents a current-current correlator. 
The retarded and advanced Green's functions of the spinor wavefunction read
\beq
\label{GFs}
G^{>}_{s,k,n;\gamma,\gamma'}(\alpha,\alpha';r,r';\tau)
=\Theta(\tau)\sum_{k}\Psi^{}_{s,k,n;\gamma}(\alpha,r)\Psi^{*}_{s,k,n;\gamma'}(\alpha',r')e^{-i(E_k-i\delta)\tau}
\]
\[
G^{<}_{s,k,n;\gamma,\gamma'}(\alpha,\alpha';r,r';\tau)
=\Theta(-\tau)\sum_{k}\Psi^{}_{s,k,n;\gamma}(\alpha,r)\Psi^{*}_{s,k,n;\gamma'}(\alpha',r')e^{-i(E_k+i\delta)\tau}
,
\eeq
where $\gamma$ and $\gamma'$ refer to the two spinor components of $\Psi^{}_{s,k,n}(\alpha,r)$. The
kernel can also be written as
\beq
K_{\mu\nu,\br\br'}(\tau)
=\sum_{k,k'}\sum_{s,s'}e^{-i(E_{s,k}-E_{s',k'})\tau}\sum_{\gamma,\gamma'}
\Psi^{}_{s,k,n;\gamma}(\alpha,r)\Psi^{*}_{s,k,n;\gamma'}(\alpha',r')
\Psi^{}_{s',k',n;\gamma'}(\alpha',r')\Psi^{*}_{s',k',n;\gamma}(\alpha,r)
\]
\[
\times
\left[
\Theta(\tau)e^{-2\delta\tau}+\Theta(-\tau)e^{2\delta\tau}\right]
=:\sum_{k,k'}\sum_{s,s'}e^{-i(E_{s,k}-E_{s',k'})\tau}\kappa_{\mu\nu,\br\br',ss',kk'}
\left[\Theta(\tau)e^{-2\delta\tau}+\Theta(-\tau)e^{2\delta\tau}\right]
.
\eeq
We note that there is a a time-oscillating current from $E_{s,k}\ne E_{s',k'}$ 
and a time-constant current from $E_{s,k}=E_{s',k'}$. For the latter we get
\beq
\label{kernel5}
\kappa_{\lambda\mu;ss,kk}(r,\alpha;r',\alpha')
=|\phi_{n}(kr)\phi_{n+1}(kr)\phi_{n}(kr')\phi_{n+1}(kr')|\rho_{s,k}^2
\]
\[
\times i^{\lambda-\mu}[e^{i\alpha+i\beta_n(kr)}+(-1)^\mu e^{-i\alpha-i\beta_n(kr)}][e^{-i\alpha'-i\beta_n(kr')}+(-1)^\lambda 
e^{i\alpha'+i\beta_n(kr')}]
,
\eeq 
where the phase shift is $\beta_n(kr)={\rm arg}(\phi_{n}(kr)\phi_{n+1}^*(kr))$.

The local current at $\bR$ at time $T$ is obtained by differentiation with respect to the vector potential 
and reads
\beq
\label{current2}
J_\lambda(\bR,T)=
-\frac{1}{2}\int_{-\infty}^\infty \sum_\mu\sum_{\br}
[K_{\lambda\mu,\bR\br}(\tau)A_{\mu,\br}(T-\tau)
+K_{\mu\lambda,\br\bR}(\tau)A_{\mu,\br}(T+\tau)] d\tau
.
\eeq
The time-dependent vector potential of a homogeneous magnetic field $B$ in $z$-direction is defined as
\beq
\label{v_potential}
\vec{A}_{\br}(t)
=\frac{1}{2}Br\be_\alpha \int e^{i\omega t}P(\omega)d\omega
\eeq
with the azimuthal unit vector $\be_\alpha$.
$P(\omega)$ is the Fourier transform of the magnetic field with 
\[
\int_{-\infty}^\infty B(t) e^{-i\omega t}dt=B P(\omega)
.
\]
For bulk modes we must sum the oscillating Bessel function over all $k_j$ values. 
The radial dependence is oscillatory for individual $k_j$ values with sign changes at the zeros of the Bessel functions.
This sum can be treated with the Abel-Plana sum formula~\cite{mello10,bellucci16}. Here we present some results
of a numerical  summation in Fig. \ref{fig:3}. We note that the radial current profile increases toward the boundary
and becomes increasingly localized near the boundary with increasing Dirac mass. 

For the edge modes a straightforward but lengthy calculation yields for Eq. (\ref{current2})
\beq
\label{av_curr1}
J_\lambda(\bR,T)=-2\pi \int_\br \sum_{\nu}\Big\{\sum_{k,k'}
\kappa_{\lambda\nu;kk'}
P(E_{k'}-E_{k})e^{-i(E_k-E_{k'})T}\Big\}A_{\nu,\br}
\eeq
with the time-independent kernel $\kappa_{\lambda\mu;kk'}$.
Since we are interested in a constant current, only diagonal kernel elements with
$k'=k$ and $s'=s$ contribute. Then we get from Eq. (\ref{kernel5}) a matrix with respect to $\lambda$ and $\mu$ as
\beq
(\kappa_{\lambda\mu;kk}) 
=4I_{n}(kr)I_{n+1}(kr)I_{n}(kR)I_{n+1}(kR)\rho_k^2
\pmatrix{
\sin\alpha\sin\alpha' & -\cos\alpha\sin\alpha'  \cr
-\sin\alpha\cos\alpha' & \cos\alpha\cos\alpha' \cr
}
.
\eeq
Thus, after the angular integration with the vector potential of Eq. (\ref{v_potential}),
we obtain a static azimuthal current $\vec{J}'(R,\alpha)=-J(R)\be_\alpha$ with
\beq
\label{current_final}
J(R)= [1+{\rm sgn}(M)]c_nI_{n}(q_nR)I_{n+1}(q_nR)
,
\eeq
where
\beq
\label{current_coeff1}
c_n=4e^2v^2\pi^2 P(0){\cal N}^{-4}\rho_{-1,q_n}^2\int_0^{R_0}I_{n}(q_nr)I_{n+1}(q_nr)B(r)r^2dr
.
\eeq
The values of $q_n$ as well as $\rho_{-1,q_n}^2$ depend on the Dirac mass $M$. Some
examples are listed in Tables I and II. Thus, the current exists only for $M>0$ as a consequence of the 
boundary condition.
The current density is proportional to $e^2v^2B/\hbar v$ with the physical unit $A/m$. 
Then the dimensionless current density reads ${\cal J}=\hbar J/e^2vB$, which is visualized in 
Fig. \ref{fig:4} with $P(0)=1$ for two typical values of the dimensionless mass parameter $\mu$.
The induced current generates a diamagnetic effect~\cite{ominato12} with the orbital magnetic moment 
\beq
\label{orbital_mm}
m_z=-\pi\int_0^{R_0} J(R)R^2dR
,
\eeq
which is small due to the small values of ${\cal J}(R)$ in Figs. \ref{fig:3}, \ref{fig:4} and the condition of the
linear response $A_\mu\ll q/R_0v e$.
Eq. (\ref{orbital_mm}) describes the edge-mode contribution to the induced orbital magnetic moment.
The total orbital magnetic moment of the disk generally contains contributions from currents associated
with both edge and bulk electronic states. The present calculation focuses on the edge contribution, which
is particularly sensitive to the sign and magnitude of the Dirac mass and the disk radius. Although bulk 
states may also contribute to the magnetic response through their associated currents, their 
contribution to the orbital magnetic moment can be obtained by spatial integration from the numerical
result presented in Fig. \ref{fig:3}.

\section{Discussion}

The results presented above reveal a close connection between the spectral properties of a confined Dirac system 
and its spatially resolved orbital currents. In contrast to translationally invariant systems, where the electronic properties
are governed primarily by the band structure, the spectrum and current distributions of a finite Dirac disk depend 
sensitively on the interplay between the Dirac mass, the sample geometry, and the boundary conditions.

A remarkable consequence of the MIT bag boundary condition is the selective formation of in-gap edge modes 
for positive Dirac mass. While extended bulk modes exist for either sign of the mass, regular exponentially localized
edge modes are supported only for $M>0$ within the boundary convention considered here. Moreover, the 
boundary condition lifts the angular-momentum degeneracy of the radial spectrum and restricts the number of 
admissible in-gap solutions. Therefore, edge sector consists of a finite number of eigenmodes, in contrast to 
the infinite spectrum of bulk modes. Consequently, its contribution to spectral quantities and electronic currents 
can be evaluated without ultraviolet regularization.

The spatial structure of the electronic currents reflects the analytical properties of the corresponding eigenmodes.
While the bulk modes are described by ordinary Bessel functions, giving rise to oscillatory radial current distributions,
the summation over all these bulk modes gives a monotonic behavior~\cite{mello10,bellucci16}.
In contrast, the edge modes are described by modified Bessel functions, resulting in currents that increase toward 
the sample boundary. This establishes a direct connection between the analytic continuation
of the spectral parameter and the spatial localization of the current-carrying states. The degree of localization 
depends on the Dirac mass, the disk radius, and the angular momentum of the corresponding eigenstate.

An important property of the MIT bag boundary condition is that it suppresses the radial current while imposing 
a definite tangential spinor polarization at the boundary. Consequently, eigenmodes satisfying the same 
boundary condition exhibit the same current orientation at the sample edge, independently of their energy 
and angular momentum. This property distinguishes the confined Dirac system from conventional 
nonrelativistic systems, in which the direction of the current is primarily associated with the orbital momentum. 
For Dirac fermions, the local current is instead determined directly by the spinor polarization.
Such currents are nondissipative and consistent with charge conservation, since a rotationally 
symmetric azimuthal current satisfies $\nabla\cdot\vec{J}=0$.
In this context, spectral asymmetry and current asymmetry represent distinct physical properties. 
Whereas the former characterizes an imbalance between positive- and negative-energy eigenstates, 
the latter depends additionally on the spinor structure of the corresponding eigenfunctions. In particular, 
particle-hole-related states can carry azimuthal currents with the same orientation. Thus, a nonvanishing 
occupied-state current does not necessarily require an asymmetric energy spectrum. The mass-selective
formation of edge modes nevertheless introduces a pronounced asymmetry in the edge contribution to
the orbital current under reversal of the Dirac mass.

A perpendicular magnetic field provides a mechanism for controlling the azimuthal currents. 
Within linear-response theory, the induced current is governed by a spatially nonlocal current-current correlation
function. The absence of translational invariance implies that even a spatially homogeneous magnetic field
can generate a strongly inhomogeneous current distribution. The disappearance of in-gap
edge modes upon reversal of the Dirac mass sign
suppresses this particular boundary contribution, although a magnetic response associated
with the bulk spectrum may remain.

The finite geometry also introduces a characteristic energy scale, $\hbar v/R_0$, which competes with the Dirac mass. 
Consequently, the dimensionless parameter $\mu$ controls the formation and number of in-gap edge states. 
Unlike the topological contribution to the Hall response of an infinite system, which is governed by the sign of the 
Dirac mass within a specified regularization~\cite{redlich84,hatsugai93,kane05a,kane05b,bernevig06}, the spatially
resolved orbital currents of a finite disk 
depend explicitly on the magnitude of the mass and the sample radius. This dependence provides an additional 
degree of control over the spatial distribution and strength of the circulating currents.

The circulating currents generate an orbital magnetic moment and therefore establish a direct connection 
between the confined electronic spectrum and the magnetic properties of the sample. The mass-selective 
formation of localized current-carrying states suggests a mechanism for controlling orbital magnetization 
through changes in the electronic band structure. This effect may be relevant to confined chiral materials, 
magnetic topological insulators, and quantum anomalous Hall systems, where the magnitude and sign 
of the effective Dirac mass can be controlled by magnetic order or other external parameters.

\section{Conclusion}

We have investigated the spectral properties and azimuthal currents of massive Dirac fermions confined to a circular disk. 
Our results demonstrate that the orbital response of a confined chiral material cannot be inferred 
from its bulk band structure alone. The boundary condition and sample geometry play an essential role
in determining both the existence of localized electronic modes and the spatial organization of their currents.
The MIT bag boundary condition supports a finite set of in-gap edge states exclusively for positive Dirac mass, whose 
contributions can be evaluated without ultraviolet regularization.  A perpendicular static
magnetic field provides a control of these spatially inhomogeneous currents. Our results establish 
a direct connection between the Dirac mass, boundary conditions, and orbital currents, suggesting a mechanism for 
controlling the magnetic response of confined chiral materials.

\end{document}